\documentclass[
  aps,prb,reprint,superscriptaddress,
  amsmath,amssymb,nobibnotes,nofootinbib,
  longbibliography,floatfix
]{revtex4-2}

\usepackage[T1]{fontenc}
\usepackage{lmodern}
\usepackage{microtype}
\usepackage{graphicx}
\usepackage{booktabs,tabularx}
\usepackage{xcolor}
\definecolor{linkblue}{RGB}{19,67,106}
\usepackage[colorlinks=true,allcolors=linkblue,bookmarksnumbered=true]{hyperref}

\hypersetup{
  pdftitle={High-throughput discovery of ambient-pressure superconductors via rapid screening of electron--phonon coupling},
  pdfauthor={Feng Zheng, Shiya Chen, Xiaoxi Zhang, Renhai Wang, Zhen Zhang, Vladimir Antropov, Kai-Ming Ho, Yang Sun}
}

\begin{document}

\title{High-throughput discovery of ambient-pressure superconductors\texorpdfstring{\\}{ }via rapid screening of electron--phonon coupling}

\author{Feng Zheng}
\thanks{F.Z. and S.C. contributed equally to this work.}
\affiliation{School of Science, Jimei University, Xiamen 361021, China}

\author{Shiya Chen}
\thanks{F.Z. and S.C. contributed equally to this work.}
\affiliation{Department of Physics, Xiamen University, Xiamen 361005, China}

\author{Xiaoxi Zhang}
\affiliation{Department of Physics, Xiamen University, Xiamen 361005, China}

\author{Renhai Wang}
\email[Corresponding author, ]{wangrh@gdut.edu.cn}
\affiliation{School of Physics and Optoelectronic Engineering, Guangdong University of Technology, Guangzhou~510006,~China}

\author{Zhen Zhang}
\affiliation{Department of Physics, Xiamen University, Xiamen 361005, China}

\author{Vladimir~Antropov}
\affiliation{Department of Physics and Astronomy, Iowa State University, Ames, Iowa 50011, USA}
\affiliation{Ames National Laboratory, U.S. Department of Energy, Ames, Iowa 50011, USA}

\author{Kai-Ming Ho}
\affiliation{Department of Physics and Astronomy, Iowa State University, Ames, Iowa 50011, USA}

\author{Yang Sun}
\email[Corresponding author, ]{yangsun@xmu.edu.cn}
\affiliation{Department of Physics, Xiamen University, Xiamen 361005, China}

\date{Dec. 30, 2026}

\begin{abstract}
Accurate calculations of electron--phonon coupling (EPC) remain a major computational bottleneck in
high-throughput searches for ambient-pressure superconductors. Here, we review recent advances in
rapid EPC screening methods based on physical approximations and machine learning. Using full EPC
calculations as benchmarks, we assess the accuracy of these methods in estimating coupling
strengths and the reliability of the resulting candidate rankings. We then examine high-throughput
searches for conventional superconductors among hydrides, borides, and borocarbides. These studies
reveal that small structural distortions can substantially alter EPC and that metal substitution
can stabilize the lattice while preserving strong coupling. We also discuss synthesis routes for
$\mathrm{X_{2}MH_{6}}$ hydrides and the challenge of retaining hydrogen upon decompression. We
further examine the roles of phonons and spin fluctuations in systems where the pairing mechanism
remains under debate. We conclude with an outlook on the high-throughput discovery of
superconductors and propose strategies for identifying materials in which spin fluctuations can
mediate pairing.
\end{abstract}

\maketitle
\setlength{\parskip}{0pt plus 1pt}

\section{Introduction}
\label{sec:introduction}

\subsection{Electron--phonon coupling and superconductivity}
\label{sec:epc}

The microscopic understanding of conventional superconductivity is based on the electron--phonon
interaction, which provides an effective attraction between electrons and leads to Cooper pairing.
Bardeen--Cooper--Schrieffer theory established the phonon-mediated mechanism~\cite{ref01}, while
Eliashberg theory included the frequency dependence of the interaction and electronic
self-energy~\cite{ref02}. McMillan~\cite{ref03} and later Allen and Dynes~\cite{ref04} developed
practical estimates of the superconducting transition temperature $T_{\mathrm{c}}$.

The Eliashberg spectral function $\alpha^2 F(\omega)$ determines the dimensionless electron--phonon
coupling (EPC) constant $\lambda$ and the logarithmic average phonon \mbox{frequency~$\omega_{\log}$},
\begin{equation}
\label{eq:eliashberg}
\begin{aligned}
\lambda &=2\int_0^\infty\!\frac{\alpha^2 F(\omega)}{\omega}\,d\omega,\\[2pt]
\omega_{\log} &=\exp\!\left[\frac{2}{\lambda}\int_0^\infty\! d\omega\,\frac{\alpha^2 F(\omega)}{\omega}\ln\omega\right].
\end{aligned}
\end{equation}

Together with the Coulomb pseudopotential $\mu^{*}$, these quantities enter the widely used
Allen--Dynes estimate of $T_{\mathrm{c}}$ for an isotropic phonon-mediated
superconductor~\cite{ref04},
\begin{equation}
\label{eq:allen-dynes}
T_{\mathrm{c}}=\frac{f_1 f_2\omega_{\log}}{1.2}
\exp\!\left[-\frac{1.04(1+\lambda)}{\lambda-\mu^*(1+0.62\lambda)}\right].
\end{equation}

Here $f_{1}$ and $f_{2}$ account for strong-coupling and spectral-shape corrections and
$\omega_{\log}$ is expressed in temperature units.

Density-functional perturbation theory (DFPT) provides a first-principles route to phonon
frequencies, electron--phonon matrix elements, and $\alpha^2 F(\omega)$~\cite{ref05,ref06}.
However, accurate coupling calculations require electronic states near the Fermi surface, phonon
eigenvectors, and the response of the self-consistent potential to atomic displacements, often
sampled over dense electronic and phonon momentum grids. Large primitive cells, complex Fermi
surfaces, soft modes, and anisotropic coupling increase the cost. Wannier interpolation has reduced
these requirements~\cite{ref07,ref08}, but a converged electron--phonon calculation remains much
more demanding than an ordinary ground-state calculation.

\raggedbottom
\subsection{Physical basis of simplified calculations}
\label{sec:physical-basis}

Inexpensive approximations to electron--phonon coupling long predate modern high-throughput
materials discovery. A particularly useful starting point separates electronic coupling from an
effective ionic restoring force. For an elemental metal in a suitable average-mode approximation,
\begin{equation}
\label{eq:hopfield}
\lambda\simeq\frac{\eta}{M\langle\omega^2\rangle},\qquad
\eta=N(E_{\mathrm F})\langle I^2\rangle.
\end{equation}

Here $\eta$ is the Hopfield parameter, $N(E_{\mathrm{F}})$ is the density of states at the Fermi
level with a consistent spin convention, $\langle I^2\rangle$ is an average squared electron--ion
matrix element, and $M\langle\omega^2\rangle$ represents the effective lattice factor~\cite{ref09}.
This separation is approximate because electronic screening affects both the coupling matrix
elements and the phonon frequencies.

The Gaspari--Gy\"orffy theory expresses the electronic contribution in terms of scattering phase
shifts and angular-momentum-resolved electronic states~\cite{ref10}. In the rigid muffin-tin
approximation (RMTA), the atomic potential is assumed to translate rigidly under displacement,
avoiding an explicit evaluation of the full momentum-dependent coupling matrix elements. This
approach has been applied to transition-metal superconductors~\cite{ref11}. Modern implementations
seek to make it suitable for automated calculations~\cite{ref12}.

A complementary family of methods uses selected frozen atomic displacements. Electronic band
shifts, changes in screening, or phonon force constants provide reduced descriptions of the
electron--phonon interaction. The zone-center metallic-screening approach of Sun et
al.~\cite{ref13} and the band-structure-based frozen-phonon approach of Dicks et al.~\cite{ref14}
illustrate recent developments. Such approaches can retain a self-consistent response to selected
distortions, but may miss important finite-wave-vector or mode-dependent coupling.

Additional savings arise from approximate lattice dynamics. Debye or Einstein frequencies, selected
phonon modes, and local force constants can replace full phonon spectra. These approximations are
most vulnerable near structural instabilities or when low-frequency modes dominate the coupling.
Thus, simplified methods differ in whether they approximate electronic matrix elements, ionic
factors, or both.

\subsection{High-throughput screening and machine learning}
\label{sec:screening}

Large structural and electronic-structure databases now contain many more candidate materials than
can routinely be assigned converged electron--phonon spectral functions and superconducting
transition temperatures. This mismatch motivates inexpensive, physically interpretable descriptors.
Hopfield parameters, scattering phase shifts, frozen-phonon responses, and approximate phonon
moments can help identify promising materials before full DFPT calculations.

Such quantities may also support machine-learning models. Training directly on reported
$T_{\mathrm{c}}$ values can mix distinct physical mechanisms and inherit selection biases from the
available experimental materials. Predicting intermediate quantities such as $\eta$, phonon
moments, $\lambda$, or $\alpha^2 F(\omega)$ offers a more physically transparent route, although
the resulting predictions remain limited by the quality and range of the underlying data.
High-throughput screening combining inexpensive descriptors and more expensive calculations has
been demonstrated by Choudhary and Garrity~\cite{ref15}.

Different approximations may supply complementary information. RMTA emphasizes electronic
scattering, whereas frozen-phonon methods explicitly probe selected displacement responses. Their
agreement or disagreement may help prioritize reference calculations, but neither alone guarantees
an accurate $T_{\mathrm{c}}$. A practical strategy therefore combines inexpensive initial
screening, targeted DFPT and Eliashberg calculations, and feedback into the database used for
subsequent predictions.

\subsection{Scope}
\label{sec:scope}

This review examines physically motivated, inexpensive estimates of electron--phonon coupling in
conventional superconductors. We compare the assumptions, computational requirements and
limitations of these methods, using full DFPT and Eliashberg calculations as references. We then
examine how the results of high-throughput searches for hydrides and boron-based compounds depend
on the stability of the proposed structures at ambient pressure. Finally, we consider how screening
might be extended to superconductors in which spin fluctuations contribute to pairing.

\section{Fast methods for evaluating electron--phonon coupling}
\label{sec:methods}

\subsection{Electron--phonon matrix elements and the Hopfield approximation}
\label{sec:hopfield}

The methods considered below differ in the part of the electron--phonon problem that they simplify.
In a conventional first-principles treatment, the matrix element for scattering an electron from
band $n$ at $\mathbf{k}$ to band $m$ at $\mathbf{k}+\mathbf{q}$ by a phonon of branch $\nu$ and
wave vector $\mathbf{q}$ is~\cite{ref05,ref06}
\begin{equation}
\label{eq:matrix-element}
\begin{aligned}
g_{mn\nu}(\mathbf{k},\mathbf{q}) &=
\left(\frac{\hbar}{2\omega_{\mathbf{q}\nu}}\right)^{1/2}
\sum_{\kappa\alpha}\frac{e_{\kappa\alpha}^{\nu}(\mathbf{q})}{\sqrt{M_\kappa}}
\\[2pt]
&\quad{}\times\bigl\langle\psi_{m,\mathbf{k}+\mathbf{q}}\big|
\partial_{\kappa\alpha,\mathbf{q}}V_{\mathrm{SCF}}
\big|\psi_{n,\mathbf{k}}\bigr\rangle.
\end{aligned}
\end{equation}

Here $M_{\kappa}$ is the mass of atom $\kappa$, $e_{\kappa\alpha}^{\nu}(\mathbf{q})$ is the
component of the normalized phonon eigenvector along direction $\alpha$, and
$\partial_{\kappa\alpha,\mathbf{q}}V_{\mathrm{SCF}}$ is the derivative of the self-consistent
potential with respect to the corresponding displacement. The Fermi-surface average of the squared
matrix elements, resolved in phonon frequency, enters $\alpha^2 F(\omega)$.

Ground-state band structures can identify metallic compounds and the orbitals that contribute to
$N(E_{\mathrm{F}})$. Even a large density of states gives little information about how strongly
those states respond to an atomic displacement. The Hopfield parameter in Eq.~\eqref{eq:hopfield}
incorporates this response. For compounds, a common approximation is to sum local
contributions~\cite{ref09,ref10,ref11,ref12},
\begin{equation}
\label{eq:rmta}
\lambda\simeq\sum_\kappa\frac{\eta_\kappa}{M_\kappa\langle\omega_\kappa^2\rangle}.
\end{equation}

In RMTA, one obtains $\eta_{\kappa}$ from the scattering phase shifts and partial densities of
states of atom $\kappa$ in the equilibrium structure. The Gaspari--Gy\"orffy expression couples
neighboring angular momentum channels, such as $p$ and $d$. Two metals with similar
$N(E_{\mathrm{F}})$ can therefore have quite different values of
$\eta_{\kappa}$~\cite{ref10,ref11}. The rigid-potential assumption becomes less accurate when the
displacement changes the shape of the potential or induces a substantial response between atomic
sites.

An independent approximation enters the lattice factor in Eq.~\eqref{eq:rmta}. A Debye or Einstein
frequency can provide a first estimate. Alternatively, local force constants obtained from selected
displacements can be combined with atomic Hopfield parameters, as in the plane-wave implementation
of Radevych et al.~\cite{ref12}. Collective motion of several atoms can be difficult to represent
by local force constants. Moreover, the phonon moment in Eq.~\eqref{eq:rmta} and $\omega_{\log}$ in
Eq.~\eqref{eq:eliashberg} weight the spectrum differently. A single effective frequency may give a
reasonable $\lambda$ and still lead to a poor estimate of $T_{\mathrm{c}}$.

\subsection{Frozen phonons, band shifts and metallic screening}
\label{sec:frozen-phonons}

A frozen-phonon calculation probes the response to a specific distortion. One can follow the shift
of an electronic band or measure the change in the force acting on the displaced atoms. For an
isolated, nondegenerate band, the first-order shift in energy for a displacement $u$ is
\begin{equation}
\label{eq:deformation}
\Delta\epsilon_{n\mathbf{k}}\simeq D_{n\mathbf{k}}u,\qquad
D_{n\mathbf{k}}=\frac{\partial\epsilon_{n\mathbf{k}}}{\partial u}.
\end{equation}

The deformation potential $D_{n\mathbf{k}}$ identifies electronic states that couple strongly to
the chosen displacement. Dicks et al.~\cite{ref14} used frozen-phonon band structures to estimate
the coupling in $\mathrm{MgB_{2}}$, $\mathrm{H_{3}S}$ and other hydrides. The derivative of a
nondegenerate eigenvalue gives a diagonal matrix element. Near a degeneracy, the displacement can
also mix bands. The choice of modes and wave vectors becomes particularly important when different
phonon branches couple to different sheets of the Fermi surface.

The forces on the displaced atoms provide a complementary measure of the coupling. When a
displacement shifts partially occupied bands, electrons can redistribute among them and reduce the
restoring force. Sun et al.~\cite{ref13} compared the frequency $\omega_{\nu}$ of a fully screened
zone-center mode with the frequency $\widetilde{\omega}_{\nu}$ obtained by holding the occupations
at their equilibrium values. The latter frequency is called unscreened in this approach, although
the electronic density is determined self-consistently in both calculations. The resulting estimate
for mode $\nu$ and the sum over optical modes at $\Gamma$ are
\begin{equation}
\label{eq:gamma}
\lambda_{\Gamma\nu}=\frac{\widetilde{\omega}_{\nu}^{\,2}-\omega_{\nu}^{\,2}}{4\omega_{\nu}^{\,2}},\qquad
\lambda_{\Gamma}=\sum_\nu\lambda_{\Gamma\nu}.
\end{equation}

The factor of four in Eq.~\eqref{eq:gamma} follows from a model with a dispersionless phonon and a
wave-vector-independent matrix element~\cite{ref13}. In a crystal, both the matrix element and the
number of electronic states connected by a phonon vary with $\mathbf{q}$. The static response at
$\Gamma$ thus provides a descriptor whose relation to the full $\lambda$ must be tested for each
family of materials.

Both frozen-phonon approaches require convergence tests with respect to displacement amplitude and
electronic sampling. In Eq.~\eqref{eq:gamma}, the two sets of forces must use the same electronic
wave vectors and weights. Degenerate partners enter the sum separately, and rigid translations are
excluded. As a mode softens towards zero frequency, small errors in its frequency have a large
effect on $\lambda_{\Gamma\nu}$. An imaginary frequency calls for examining the structure along the
unstable mode before estimating $T_{\mathrm{c}}$~\cite{ref16,ref17}.

\subsection{Brillouin-zone sampling, compression and machine learning}
\label{sec:sampling}

When microscopic matrix elements are available, much of the remaining cost lies in integrating them
over the Brillouin zone. Calculations at selected $\mathbf{q}$ points can identify strongly coupled
branches. Wannier interpolation reconstructs the interaction on dense grids from a coarser set of
first-principles perturbations~\cite{ref07,ref08}. The improved tetrahedron method of Kawamura et
al.~\cite{ref18} addresses the numerical integration over electronic states. A narrow region of
strong coupling or a localized phonon anomaly can require finer sampling in either approach.

Luo et al.~\cite{ref19} used a singular value decomposition of the interaction in a localized
basis. In the systems they studied, a small fraction of the singular components sufficed to
reproduce several electron--phonon properties, including $T_{\mathrm{c}}$. The initial calculation
of the interaction is still required. The savings come from storing and repeatedly evaluating a
much smaller set of matrix elements.

Machine learning can reduce the cost of screening a new structure once reference calculations are
available for a training set. The choice of target determines which quantities can be recovered. A
model trained on atomic Hopfield parameters still requires estimates of the lattice factors in
Eq.~\eqref{eq:rmta}. A model trained on spectral functions, such as BETE-NET~\cite{ref20}, gives
access to both $\lambda$ and $\omega_{\log}$ through Eq.~\eqref{eq:eliashberg}. Its usefulness in a
search depends on how well the training set represents the bonding environments of the candidate
structures.

Table~\ref{tab:methods} summarizes the inputs and limitations of these methods. In a multistage
search~\cite{ref15}, electronic and structural criteria first reduce the number of candidates.
Inexpensive coupling estimates can then guide the choice of structures for full phonon dispersions
and converged EPC calculations. A useful test of this procedure is to include some compounds for
which different approximations give conflicting predictions.

\begin{table*}[t]
\centering
\caption{Fast approaches to electron--phonon coupling and the information required for each calculation.}
\label{tab:methods}
\small
\setlength{\tabcolsep}{5pt}
\renewcommand{\arraystretch}{1.12}
\begin{tabularx}{\linewidth}{@{}
  >{\hsize=.85\hsize\linewidth=\hsize\raggedright\arraybackslash}X
  >{\hsize=1.01\hsize\linewidth=\hsize\raggedright\arraybackslash}X
  >{\hsize=.99\hsize\linewidth=\hsize\raggedright\arraybackslash}X
  >{\hsize=1.15\hsize\linewidth=\hsize\raggedright\arraybackslash}X@{}}
\toprule
\textbf{Approach}
  & \textbf{Required input}
  & \textbf{Quantity obtained}
  & \textbf{Main limitation} \\
\midrule
Electronic screening criteria~\cite{ref15}
  & Bands, orbital character and bonding
  & Metallicity and states near $E_{\mathrm{F}}$
  & No response to an atomic displacement \\
\addlinespace[4pt]
Hopfield and RMTA~\cite{ref09,ref10,ref11,ref12}
  & Scattering phase shifts and local force constants
  & Electronic factor $\eta$ and approximate $\lambda$
  & Assumes rigid potentials and approximate ionic factors \\
\addlinespace[4pt]
Frozen-phonon band shifts~\cite{ref14}
  & Bands at selected displacements
  & Deformation potentials and estimates of coupling
  & Band mixing and finite wave vectors need additional sampling \\
\addlinespace[4pt]
Metallic screening at $\Gamma$~\cite{ref13}
  & Force constants with relaxed and fixed occupations
  & Mode contributions to $\lambda_{\Gamma}$
  & Coupling away from $\Gamma$ can change the ranking \\
\addlinespace[4pt]
Reduced lattice dynamics~\cite{ref09,ref12}
  & Local force constants or selected frequencies
  & Effective vibrational moments
  & Soft branches and spectral weight may be missed \\
\addlinespace[4pt]
Interpolation and integration~\cite{ref07,ref08,ref18}
  & Microscopic matrix elements on a mesh
  & Brillouin-zone averages of EPC
  & Localized features require convergence tests \\
\addlinespace[4pt]
Low-rank compression~\cite{ref19}
  & Previously calculated EPC matrices
  & Compact interaction for repeated evaluations
  & Initial calculation of matrices is still required \\
\addlinespace[4pt]
Learned spectra~\cite{ref20}
  & Structures and a training set of spectra
  & Predicted $\alpha^2 F(\omega)$, $\lambda$ and $\omega_{\log}$
  & Transfer to new structural families requires validation \\
\bottomrule
\end{tabularx}
\end{table*}

\subsection{Benchmarks against full electron--phonon calculations}
\label{sec:benchmarks}

\begin{figure}[!tbp]
  \centering
  \includegraphics[width=8cm]{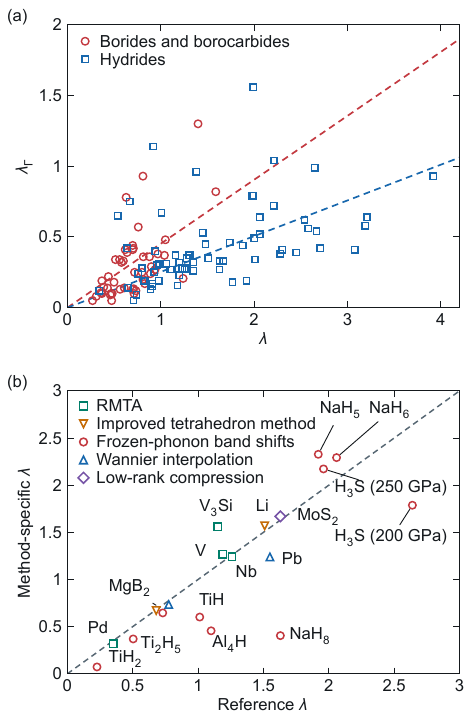}
  \caption{Comparison of zone-center screening and accelerated calculations of electron--phonon
coupling. (a) Mode-summed $\lambda_{\Gamma}$ versus full-zone $\lambda$ for borides and
borocarbides (46 entries) and hydrides (72
entries)~\cite{ref13,ref16,ref21,ref22,ref23,ref24,ref25,ref26,ref27,ref28,ref29,ref30}. The dashed
lines are separate fits through the origin. The hydride fit includes the point for
$\mathrm{CaH_{6}}$ at 100~GPa ($\lambda=5.81$), which lies outside the plotted range. (b) Estimates
of $\lambda$ obtained by the indicated methods versus their respective reference
values~\cite{ref08,ref12,ref14,ref18,ref19}. The dashed line marks equality. The methods were
tested on different sets of materials.}
  \label{fig:benchmark}
\end{figure}

Figure~\ref{fig:benchmark} compares the results of fast calculations with reference values of
$\lambda$. The appropriate comparison depends on the quantity being calculated. For a screening
descriptor, the question is how closely it follows changes in $\lambda$ across a series of
compounds. For methods that estimate $\lambda$ itself, the deviation from the reference value
measures the error directly.

In Fig.~\ref{fig:benchmark}(a), the slope of $\lambda_{\Gamma}$ versus $\lambda$ is 0.45 for the
borides and borocarbides and 0.25 for the
hydrides~\cite{ref13,ref16,ref21,ref22,ref23,ref24,ref25,ref26,ref27,ref28,ref29,ref30}. Despite
the different slopes, the Spearman rank correlation between $\lambda_{\Gamma}$ and $\lambda$ is
0.60 in both datasets. This moderate correlation supports the use of $\lambda_{\Gamma}$ for
preliminary screening, but full calculations can reverse the ranking of individual compounds
(Section~\ref{sec:diborides}). The scatter within each group limits the use of either slope to
convert an individual $\lambda_{\Gamma}$ into a full-zone coupling constant. For example, in
$\mathrm{CaH_{6}}$ at 100~GPa, zone-boundary vibrations contribute substantially to $\lambda$.
Increasing the pressure to 150~GPa reduces $\lambda_{\Gamma}$ from 1.06 to 0.42 and $\lambda$ from
5.81 to 2.71~\cite{ref13,ref21,ref22}. The zone-center response captures the decrease in coupling
with pressure, although it underestimates the magnitude at both pressures.

In Fig.~\ref{fig:benchmark}(b), the diagonal corresponds to agreement with the reference
calculation. RMTA gives values close to the reference for V, Nb and Pd but overestimates $\lambda$
for $\mathrm{V_{3}Si}$~\cite{ref12}. The frozen-phonon band shifts yield a substantial
underestimate for $\mathrm{NaH_{8}}$~\cite{ref14}. Several results obtained by interpolation,
compression or improved integration lie close to the diagonal~\cite{ref08,ref18,ref19}. These
methods start with microscopic matrix elements. Comparing accuracy and cost across methods would
require a common set of test materials and inclusion of the time spent generating these matrix
elements.

Published searches based on $\lambda_{\Gamma}$ cover hundreds of related compounds, including 290
cubic $\mathrm{X_{2}MH_{6}}$ compositions~\cite{ref29} and 443 metallic borides~\cite{ref23}. For
selected compounds, we can follow the results of the initial screen through full EPC calculations
and, in some cases, synthesis and transport measurements. In Sections~\ref{sec:hydrides} and~\ref{sec:borides}, we ask how much of
the coupling predicted for an ideal structure survives changes in hydrogen content, lattice
relaxation or chemical substitution.

\section{Perovskite-derived hydrides at ambient pressure}
\label{sec:hydrides}

Extended hydrogen networks in the highest-$T_{\mathrm{c}}$ hydrides require megabar
pressures~\cite{ref31,ref32,ref33}. Complex transition-metal hydrides offer a way to stabilize
hydrogen-rich units at much lower pressures. Strong local metal--hydrogen bonds hold the
coordination units together, while the surrounding cations influence the filling and orbital
character of the bands at the Fermi level~\cite{ref29,ref34,ref35,ref36}. This separation of roles
allows the electronic states to be tuned by cation substitution, provided the hydrogen content of
the coordination units can be maintained.

\subsection{Structural diversity and theoretical predictions}
\label{sec:hydride-structures}

\begin{figure*}[t]
  \centering
  \includegraphics[trim=0 6pt 0 0]{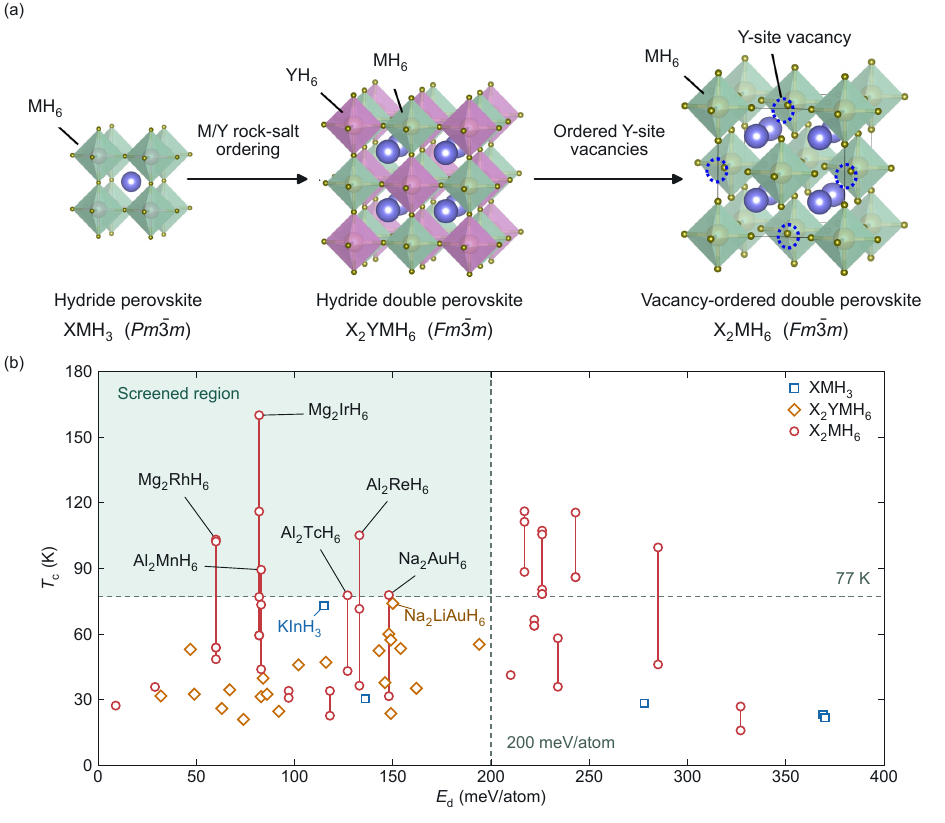}
  \caption{Structural relationships and predictions for perovskite-derived hydrides at ambient
pressure. (a) Ordering of the octahedral cations in $\mathrm{XMH_{3}}$ gives
$\mathrm{X_{2}YMH_{6}}$. Removal of Y leaves isolated $\mathrm{MH_{6}}$ octahedra. (b) Predicted
$T_{\mathrm{c}}$ versus $E_{\mathrm{d}}$ for 44 compounds. We use published values for
$\mathrm{XMH_{3}}$ and $\mathrm{X_{2}YMH_{6}}$~\cite{ref36,ref37} and recalculate $E_{\mathrm{d}}$
for $\mathrm{X_{2}MH_{6}}$. Vertical lines span the reported $T_{\mathrm{c}}$
values~\cite{ref29,ref34,ref35,ref36,ref37,ref38,ref39}. The nearly overlapping lines at 82 and
83~meV per atom correspond to $\mathrm{Mg_{2}IrH_{6}}$ and $\mathrm{Al_{2}MnH_{6}}$, with lower
limits of 59 and 44~K, respectively~\cite{ref36}. Shading marks the region above 77~K and below
200~meV per atom.}
  \label{fig:hydrides}
\end{figure*}

In the ideal cubic hydride perovskite $\mathrm{XMH_{3}}$ ($Pm\overline{3}m$), each H atom bridges
two M centers, and corner-sharing $\mathrm{MH_{6}}$ octahedra form a three-dimensional network.
Rock-salt ordering of M and Y on the octahedral sites produces the double perovskite
$\mathrm{X_{2}YMH_{6}}$ ($Fm\overline{3}m$), in which $\mathrm{MH_{6}}$ and $\mathrm{YH_{6}}$
octahedra alternate. If the Y sites are left vacant, the structure becomes the
$\mathrm{K_{2}PtCl_{6}}$-type vacancy-ordered double perovskite $\mathrm{X_{2}MH_{6}}$
($Fm\overline{3}m$), built from isolated $\mathrm{MH_{6}}$ octahedra, as shown in
Fig.~\ref{fig:hydrides}(a)~\cite{ref29,ref36,ref37}. The three families are thus distinguished by
how the metal--hydrogen octahedra are connected. Cation substitution further shifts the electronic
states at the Fermi level and the hydrogen vibrations coupled to them, and many members of these
families are predicted to superconduct at ambient
pressure~\cite{ref29,ref34,ref35,ref36,ref37,ref38,ref39}.

Zheng et al.~\cite{ref29} screened 290 cubic $\mathrm{X_{2}MH_{6}}$ compositions at zero pressure.
Of the 199 retained after a magnetic-moment screen, 32 met the study-specific criterion
$\lambda_{\Gamma}>0.3$ and 26 were dynamically stable. Six lay within about 80~meV per atom of the
convex hull used in that study. Full EPC calculations predicted $T_{\mathrm{c}}$ values above 50~K
for $\mathrm{Mg_{2}RhH_{6}}$, $\mathrm{Mg_{2}IrH_{6}}$, $\mathrm{Al_{2}MnH_{6}}$ and
$\mathrm{Li_{2}CuH_{6}}$. In the Rh and Ir compounds, the large linewidths of the doubly degenerate
$E_{\mathrm{g}}$ hydrogen modes at $\Gamma$ provided a microscopic explanation for their selection.
In $\mathrm{Al_{2}MnH_{6}}$, the same modes had much smaller linewidths~\cite{ref29}.

How do the $\mathrm{X_{2}MH_{6}}$ candidates compare with hydrides in which adjacent octahedra
share hydrogen atoms? Figure~\ref{fig:hydrides}(b) compiles published $T_{\mathrm{c}}$ predictions
for 44 compounds across all three families and compares them with the energy above the convex hull,
$E_{\mathrm{d}}$. For the five perovskites, including inverted perovskites, and 21 double
perovskites, both quantities were taken from Cerqueira et al.~\cite{ref36} and Pires et
al.~\cite{ref37}. For $\mathrm{KInH_{3}}$, the only overlap between these two datasets in these
families, both studies report $T_{\mathrm{c}}=73$~K. We use the more recent $E_{\mathrm{d}}$ of
115~meV per atom~\cite{ref37}. $\mathrm{Na_{2}LiAuH_{6}}$ has the highest predicted
$T_{\mathrm{c}}$ among the double perovskites (74~K)~\cite{ref37}.

The highest prediction for a vacancy-ordered double perovskite reaches 160~K for
$\mathrm{Mg_{2}IrH_{6}}$~\cite{ref34}. Fifteen of the 18 $\mathrm{X_{2}MH_{6}}$ compounds have been
examined by more than one group~\cite{ref29,ref34,ref35,ref36,ref37,ref38,ref39}. Part of the
spread in $T_{\mathrm{c}}$ arises from the treatment of the electron--phonon and Coulomb
interactions. For instance, Cerqueira et al.~\cite{ref36} obtained 59.4~K for
$\mathrm{Mg_{2}IrH_{6}}$ in their initial calculation and 77.0~K with refined sampling and an
isotropic Eliashberg calculation. Similarly, Zheng et al.~\cite{ref29} initially estimated
$T_{\mathrm{c}}$ for a series of $\mathrm{X_{2}MH_{6}}$ hydrides. In a subsequent study, the same
group~\cite{ref39} revised these estimates by including the Allen--Dynes strong-coupling and
spectral-shape factors $f_{1}$ and $f_{2}$ in Eq.~\eqref{eq:allen-dynes}.

The set of competing phases also varies among studies. We therefore recalculate $E_{\mathrm{d}}$
for all 18 $\mathrm{X_{2}MH_{6}}$ compounds using the projector augmented-wave method and the
Perdew--Burke--Ernzerhof exchange--correlation functional. We supplement structures from the
Materials Project~\cite{ref40} and Alexandria~\cite{ref41} databases with recently synthesized
phases in Mg--Ir--H~\cite{ref42,ref43}, Mg--Rh--H~\cite{ref44} and Mg--Pt--H~\cite{ref45}. For
cubic $\mathrm{Mg_{2}IrH_{5}}$ and $\mathrm{Mg_{2}RhH_{5}}$, we randomly distribute hydrogen
vacancies in fourfold supercells at a site occupancy of $5/6$. After removing \mbox{symmetry-equivalent}
arrangements, we relax the remaining configurations and include the lowest-energy structure of each
compound in the convex hull.

We use $T_{\mathrm{c}}>77$~K and $E_{\mathrm{d}}<200$~meV per atom to identify candidates for
closer experimental consideration. The first criterion selects predictions above the normal boiling
point of nitrogen. The second admits metastable phases over a relatively broad range of
energies~\cite{ref46,ref47}. This wider energy window allows us to compare all three families,
including compounds excluded by the more restrictive stability criterion in the original
$\mathrm{X_{2}MH_{6}}$ search~\cite{ref29}.

Six compounds fall within the shaded region of Fig.~\ref{fig:hydrides}(b) according to at least one
$T_{\mathrm{c}}$ prediction, all belonging to the $\mathrm{X_{2}MH_{6}}$ family. Only
$\mathrm{Mg_{2}RhH_{6}}$ and $\mathrm{Mg_{2}IrH_{6}}$ have more than one prediction of
$T_{\mathrm{c}}$ above 77~K in this compilation. Their recalculated $E_{\mathrm{d}}$ values are 60
and 82~meV per atom, respectively. Both have been examined in five theoretical studies, with
predicted $T_{\mathrm{c}}$ values ranging from 49 to 103~K for $\mathrm{Mg_{2}RhH_{6}}$ and from 59
to 160~K for $\mathrm{Mg_{2}IrH_{6}}$~\cite{ref34,ref35,ref36,ref37,ref39}.
$\mathrm{Al_{2}MnH_{6}}$, $\mathrm{Al_{2}TcH_{6}}$, and $\mathrm{Al_{2}ReH_{6}}$ form an
isoelectronic series of group-7 metals, from $3d$ to $5d$, with maximum predicted $T_{\mathrm{c}}$
values of 89, 78, and 105~K, respectively~\cite{ref34,ref36,ref39}. Among the three,
$\mathrm{Al_{2}MnH_{6}}$ merits particular experimental attention, as its $E_{\mathrm{d}}$ of
83~meV/atom is comparable to that of $\mathrm{Mg_{2}IrH_{6}}$. $\mathrm{Na_{2}AuH_{6}}$ is the only
alkali-metal hydride within the screened region, although its two reported $T_{\mathrm{c}}$ values
differ substantially (32 and 78~K)~\cite{ref34,ref36}.

\subsection{Hydrogen stoichiometry and experimental access to \texorpdfstring{$\mathrm{X_{2}MH_{6}}$}{X2MH6}}
\label{sec:stoichiometry}

Experiments on Mg--Ir--H and Mg--Rh--H have produced the predicted cubic metal
frameworks~\cite{ref42,ref43,ref44}. The challenge is to fill all six hydrogen sites around each
transition metal and retain that occupancy upon decompression.

As shown in Fig.~\ref{fig:uptake}(a), Hansen et al.~\cite{ref42} synthesized cubic
$\mathrm{Mg_{2}IrH_{5}}$ at 450~$^{\circ}$C under 100--250~bar of $\mathrm{H_{2}}$. The same phase
was also obtained at 28~GPa and approximately 1700~K. $\mathrm{Mg_{2}IrH_{5}}$ shares the cubic
metal framework of the predicted superconducting $\mathrm{Mg_{2}IrH_{6}}$, with an average hydrogen
site occupancy of $5/6$ arising from the random distribution of one vacancy over the six equivalent
sites surrounding each Ir atom. Calculations revealed no appreciable energy barrier to vacancy
filling once an additional hydrogen atom was introduced into an interstitial site of
$\mathrm{Mg_{2}IrH_{5}}$, suggesting that $\mathrm{Mg_{2}IrH_{6}}$ might be accessible through
non-equilibrium hydrogen insertion.

Further hydrogenation of $\mathrm{Mg_{2}IrH_{5}}$ by Sinha et al.~\cite{ref43} at approximately
40~GPa and laser-heating temperatures below 1000~K yielded $\mathrm{Mg_{2}IrH_{7}}$. In this phase,
all six hydrogen sites surrounding Ir are occupied, with an additional hydrogen atom residing at an
interstitial site. The formation of $\mathrm{Mg_{2}IrH_{7}}$ opened up an alternative route to
$\mathrm{Mg_{2}IrH_{6}}$ originally proposed by Dolui et al.~\cite{ref34}, through selective
removal of the interstitial hydrogen below 6~GPa. Upon decompression at room temperature, however,
$\mathrm{Mg_{2}IrH_{7}}$ reverted to $\mathrm{Mg_{2}IrH_{5}}$ at approximately 20~GPa, well before
reaching the pressure range predicted to favor the formation of $\mathrm{Mg_{2}IrH_{6}}$. The
sample remained insulating throughout decompression.

Although $\mathrm{Mg_{2}IrH_{6}}$ has yet to be isolated, hydrogenation of the Rh analogue gives a
superconducting phase (Fig.~\ref{fig:uptake}(b)). Wu et al.~\cite{ref44} first prepared tetragonal
$\mathrm{Mg_{2}RhH_{5}}$ ($P4/nmm$) at 6~GPa and 900~$^{\circ}$C, in which each Rh atom is
coordinated by five hydrogen atoms in a square-pyramidal geometry. Subsequent hydrogenation at
30--70~GPa and 1000--1800~K yielded a cubic phase assigned to $\mathrm{Mg_{2}RhH_{6}}$
($Fm\overline{3}m$) from its volume expansion and Raman spectra~\cite{ref44}.

The additional hydrogen introduces an electron into the Rh--H antibonding bands, giving rise to
metallic conductivity. Zero resistance and the suppression of $T_{\mathrm{c}}$ by a magnetic field
support superconductivity, with $T_{\mathrm{c}}$ reaching 24~K near 30~GPa and 29~K at 53~GPa. Wu
et al. attributed some of the sample-to-sample variation in $T_{\mathrm{c}}$ to differences in
hydrogen content~\cite{ref44}.

Upon decompression below approximately 30~GPa, superconductivity disappeared as
$\mathrm{Mg_{2}RhH_{6}}$ lost hydrogen. The phase recovered at 0.66~GPa was identified as cubic
$\mathrm{Mg_{2}RhH_{5}}$, distinct from the original tetragonal precursor. The cubic metal
framework was retained, but the hydrogen site occupancy decreased to $5/6$, accompanied by a return
to insulating behavior~\cite{ref44}.

\onecolumngrid
\noindent\begin{minipage}[b]{\textwidth}
  \makeatletter
  \def\@captype{figure}
  \makeatother
  \centering
  \includegraphics[trim=0 9pt 0 -12pt]{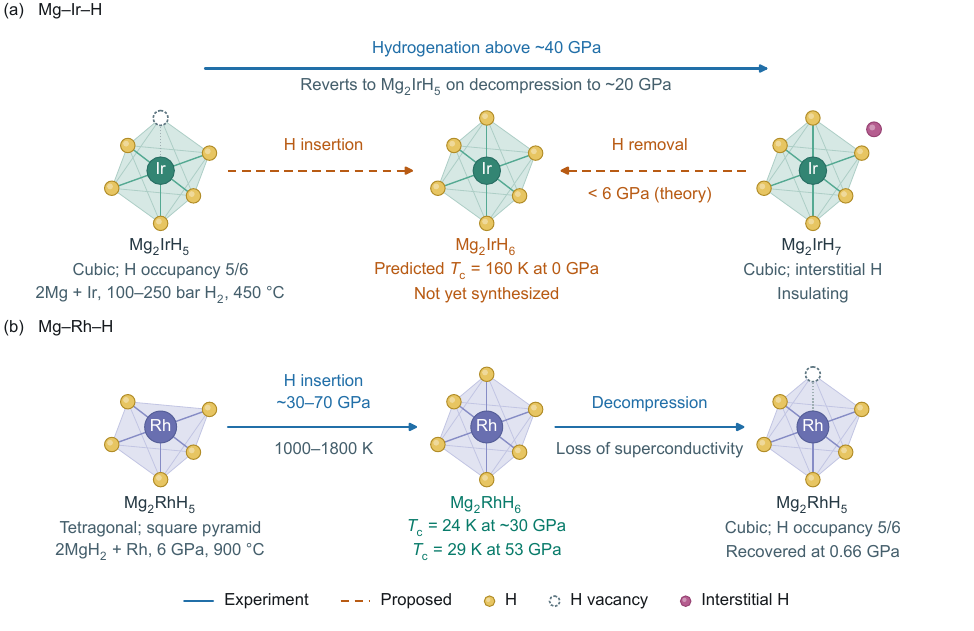}
  \caption{Hydrogen uptake and release in Mg--Ir--H and Mg--Rh--H. (a) The solid arrow summarizes
the observed hydrogenation of $\mathrm{Mg_{2}IrH_{5}}$ toward
$\mathrm{Mg_{2}IrH_{7}}$~\cite{ref43}. Dashed arrows indicate proposed routes to cubic
$\mathrm{Mg_{2}IrH_{6}}$~\cite{ref34,ref42}. (b) Hydrogenation of tetragonal
$\mathrm{Mg_{2}RhH_{5}}$ yields a superconducting phase assigned to $\mathrm{Mg_{2}RhH_{6}}$. The
recovered $\mathrm{Mg_{2}RhH_{5}}$ has cubic average symmetry~\cite{ref44}. Open circles illustrate
vacancies schematically. The drawings omit Mg and do not specify a unique vacancy arrangement.}
  \label{fig:uptake}
\end{minipage}\par
\newpage
\twocolumngrid

These two synthesis paths expose different limitations of the ambient-pressure predictions.
Hydrogenation of the Ir compound bypassed the desired stoichiometry, whereas the superconducting Rh
phase lost hydrogen on decompression. A phase diagram for $\mathrm{X_{2}MH_{6}}$ must therefore
include phases with different hydrogen contents even when they share the same metal framework. In
$\mathrm{Mg_{2}IrH_{5}}$, for example, the configurational entropy of disordered hydrogen vacancies
may further stabilize the hydrogen-deficient phase at finite temperature~\cite{ref42}.

\subsection{Electronic structure and superconductivity of \texorpdfstring{$\mathrm{X_{2}MH_{6}}$}{X2MH6}}
\label{sec:hydride-epc}

\begin{figure}[!tbp]
  \centering
  \includegraphics[width=8cm]{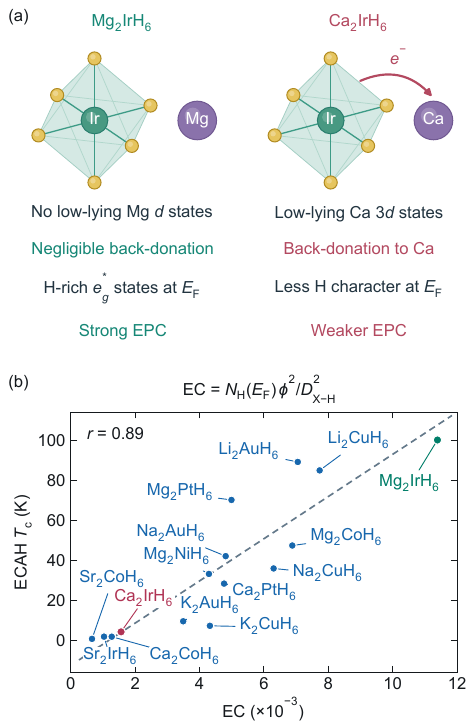}
  \caption{Cation-dependent electron--phonon coupling and an electronic descriptor for
$\mathrm{X_{2}MH_{6}}$. (a) The arrow denotes partial redistribution of charge toward Ca $3d$
states~\cite{ref48}. (b) Electron-constrained average hybrid $T_{\mathrm{c}}$ versus EC for 15
hydrides, redrawn from Fig.~5 of Zheng et al.~\cite{ref49}. Coordinates are digitized estimates.
The dashed line is a linear fit.}
  \label{fig:hybridization}
\end{figure}

Even when all $\mathrm{MH_{6}}$ octahedra are intact, the choice of the surrounding cation can
change the coupling substantially. $\mathrm{Mg_{2}IrH_{6}}$ and $\mathrm{Ca_{2}IrH_{6}}$ illustrate
this effect at fixed nominal electron count~\cite{ref48}. In $\mathrm{Mg_{2}IrH_{6}}$, the absence
of low-lying Mg $d$ states allows the additional electron to occupy Ir--H antibonding
$e_{\mathrm{g}}^{*}$ states with appreciable hydrogen character at $E_{\mathrm{F}}$
(Fig.~\ref{fig:hybridization}(a)). In $\mathrm{Ca_{2}IrH_{6}}$, low-lying Ca $3d$ states accept
part of this charge from the $\mathrm{IrH_{6}}$ units, reducing the weight of hydrogen states at
$E_{\mathrm{F}}$ and weakening the coupling~\cite{ref48}.

Zheng et al.~\cite{ref49} investigated how chemical substitution affects superconductivity across a
broader range of $\mathrm{X_{2}MH_{6}}$ compounds. To compare the electronic contributions to
$T_{\mathrm{c}}$ on a common phonon basis, they introduced the electron-constrained average hybrid
$T_{\mathrm{c}}$. For each compound, they combined its electronic parameters with the phonon
spectra of all $\mathrm{X_{2}MH_{6}}$ compounds studied and averaged the resulting $T_{\mathrm{c}}$
values. They further proposed an empirical descriptor of electronic contribution (EC) to
superconductivity,
\begin{equation}
\label{eq:ec}
\mathrm{EC}=\frac{N_{\mathrm{H}}(E_{\mathrm{F}})\times\phi^2}{D_{\mathrm{X}\text{--}\mathrm{H}}^2}
\end{equation}
where $N_{\mathrm{H}}(E_{\mathrm{F}})$ is the hydrogen-projected density of states at the Fermi
level, $\phi$ is the hydrogen networking value derived from the electron localization
function~\cite{ref50}, and $D_{\mathrm{X}\text{--}\mathrm{H}}$ is the X--H distance. Across 15
compounds, EC correlates with the electron-constrained average hybrid $T_{\mathrm{c}}$ ($r=0.89$,
Fig.~\ref{fig:hybridization}(b))~\cite{ref49}. $\mathrm{Mg_{2}IrH_{6}}$ lies at the upper end of
this trend because it combines substantial hydrogen character at $E_{\mathrm{F}}$ with a
well-connected hydrogen electronic network and a short Mg--H distance.

Equations~\eqref{eq:gamma} and~\eqref{eq:ec} suggest a sequence for choosing substitutions within
the $\mathrm{X_{2}MH_{6}}$ family. The electronic descriptor identifies cations that favor
hydrogen-derived states at the Fermi level. Frozen displacements then establish which hydrogen
vibrations couple to those states. Both steps assume a particular hydrogen content. The return to
insulating behavior in hydrogen-deficient $\mathrm{Mg_{2}RhH_{5}}$ shows how readily a change in
stoichiometry can invalidate that assumption.

\section{Borides and boron--carbon materials}
\label{sec:borides}

\subsection{Strong electron--phonon coupling near the edge of lattice stability}
\label{sec:diborides}

In the hydrides, a change in hydrogen content can remove the electronic states needed for pairing.
In metal diborides, even a distortion at fixed composition can have a similar effect. In
$\mathrm{MgB_{2}}$, with $T_{\mathrm{c}}=39$~K~\cite{ref51}, the partially occupied $\sigma$ bands
are sensitive to the B--B bond length and couple strongly to the in-plane $E_{\mathrm{2g}}$
vibrations. The two components of this mode account for nearly all of the zone-center response
($\lambda_{\Gamma}=0.44$)~\cite{ref13}. Replacing Mg with two metal species changes both the band
filling and the forces on the boron sheets. The effect of substitution on EPC therefore depends on
how the boron sheets and the intervening metal atoms relax~\cite{ref16,ref24}.

Two distinct measures of stability enter this comparison~\cite{ref16,ref24}. The energy above the
convex hull measures the driving force for decomposition. The phonon dispersion tests the stability
of a given structure against small displacements. A metastable phase can have real phonon
frequencies throughout the Brillouin zone, while a phase close to the hull may still lower its
energy by distorting.

\begin{figure}[!tbp]
  \centering
  \includegraphics[width=8cm]{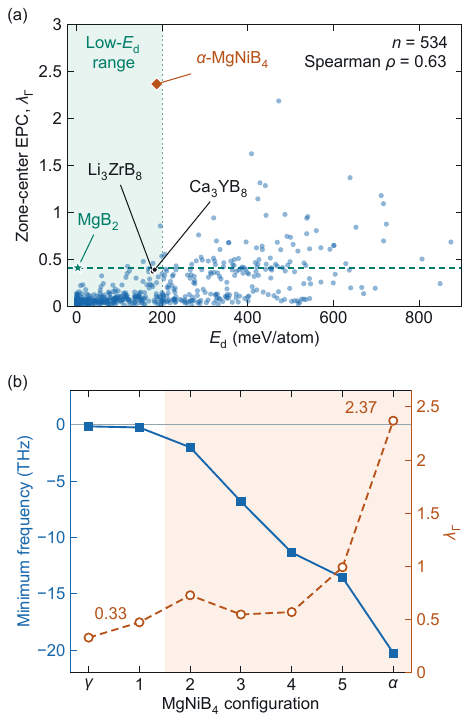}
  \caption{Electron--phonon coupling and stability in metal diborides. (a) The horizontal dashed
line marks the $\mathrm{MgB_{2}}$ reference value ($\lambda_{\Gamma}=0.41$) used in this survey.
Shading marks $E_{\mathrm{d}}<200$~meV per atom~\cite{ref16,ref24}. (b) Minimum phonon frequency
along the sampled wave-vector path (blue squares) and $\lambda_{\Gamma}$ (orange circles) for seven
$\mathrm{MgNiB_{4}}$ configurations~\cite{ref16}. Imaginary frequencies are plotted as negative
values. The shaded region highlights configurations with pronounced imaginary modes. For $\gamma$
and configurations 1--5, the sum in Eq.~\eqref{eq:gamma} includes only $\Gamma$ modes with both
screened and unscreened frequencies of at least 0.01~THz. This excludes one unstable optical mode
in each of configurations 4 and 5. The value for $\alpha$ comes from Table~I of Ref.~\cite{ref16}.}
  \label{fig:diborides}
\end{figure}

The 534 binary and ternary diboride entries in Fig.~\ref{fig:diborides}(a) show a clear trade-off.
The rank correlation between $E_{\mathrm{d}}$ and $\lambda_{\Gamma}$ is positive (Spearman
$\rho=0.63$), so stronger coupling tends to occur farther from the convex hull. Only 6 of the 306
entries below 200~meV per atom exceed the $\mathrm{MgB_{2}}$ value in this survey, compared with 74
of the 228 entries at higher energies~\cite{ref16,ref24}. For candidates in the lower-energy
region, the next question is whether $\lambda_{\Gamma}$ and the full $\lambda$ give the same
ranking.

$\mathrm{Li_{3}ZrB_{8}}$ and $\mathrm{Ca_{3}YB_{8}}$ lie close together in
Fig.~\ref{fig:diborides}(a). Their $\lambda_{\Gamma}$ values are 0.37 and 0.39, respectively, yet
the full Brillouin-zone calculations give $\lambda=1.04$ and 0.64~\cite{ref24}. In
$\mathrm{Li_{3}ZrB_{8}}$, the boron bond-stretching modes couple to electrons over a broad range of
wave vectors. In $\mathrm{Ca_{3}YB_{8}}$, much of this coupling is concentrated along $\Gamma$--A.
The corresponding isotropic estimates of $T_{\mathrm{c}}$ are 38 and 10~K. The same approximation
yields 19~K for $\mathrm{MgB_{2}}$, well below the measured 39~K. The comparison therefore
illustrates how the momentum dependence of EPC can reverse a ranking inferred from $\Gamma$ alone.

$\mathrm{MgNiB_{4}}$ provides a complementary test at fixed composition. The $\alpha$ structure
stands out among the lower-energy structures with $\lambda_{\Gamma}=2.37$, yet its phonon spectrum
contains a pronounced instability. Following the distortion to the $\gamma$ structure displaces Mg
and Ni in opposite directions and lowers the energy by only about 3~meV per atom~\cite{ref16}. This
small energy gain accompanies a roughly sevenfold reduction in $\lambda_{\Gamma}$. The lattice
constants alone would give little indication of this change. The in-plane parameter differs by less
than 0.01~\AA{} between the two structures.

Figure~\ref{fig:diborides}(b) traces this distortion in reverse, from $\gamma$ through five
intermediate configurations to $\alpha$. The minimum phonon frequency decreases steadily, while
$\lambda_{\Gamma}$ rises from 0.33 at $\gamma$ to 0.73 at configuration 2, falls to 0.55 at
configuration 3 and then rises to 2.37 at $\alpha$. As the metal atoms approach their high-symmetry
positions, a peak develops in the electronic density of states at the Fermi level. The
mode-resolved calculations also show changes in the electron--phonon matrix elements~\cite{ref16}.
Consequently, the coupling cannot be inferred from the minimum frequency alone. In particular, the
minimum along a phonon path and the sum over zone-center modes need not involve the same vibration.

\begin{figure*}[t]
  \centering
  \includegraphics{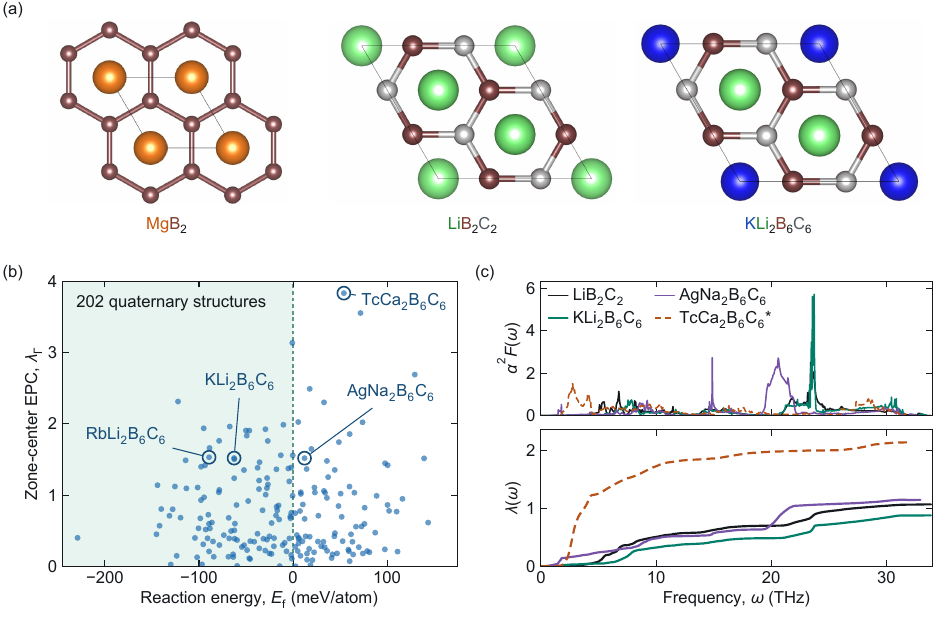}
  \caption{Metal cosubstitution in layered borocarbides. (a) Projections of $\mathrm{MgB_{2}}$,
$\mathrm{LiB_{2}C_{2}}$ and $\mathrm{KLi_{2}B_{6}C_{6}}$. Blue and green spheres in the last
structure denote K and Li. (b) $\lambda_{\Gamma}$ versus reaction energy $E_{\mathrm{f}}$ for 202
quaternary structures. Shading marks $E_{\mathrm{f}}<0$. Open circles highlight the four compounds
discussed in the text. (c) Eliashberg functions and cumulative coupling for selected
compounds~\cite{ref52}. The asterisk denotes the nonmagnetic calculation for
$\mathrm{TcCa_{2}B_{6}C_{6}}$.}
  \label{fig:borocarbides}
\end{figure*}

The relaxed $\gamma$ phase retains appreciable coupling. Full calculations give $\lambda=0.60$ and
$T_{\mathrm{c}}=11.7$~K, with Ni vibrations contributing about 40\% of $\lambda$~\cite{ref16}.
Their lower frequencies reduce the logarithmic phonon frequency relative to $\mathrm{MgB_{2}}$.
Thus, even when two compounds have comparable integrated coupling, shifting spectral weight from
boron stretching to metal motion can lower the temperature scale for pairing.

\subsection{Stabilizing boron and boron--carbon frameworks}
\label{sec:frameworks}

One approach to the instability of substituted diborides is to start from experimentally known
boride structures. Chen et al.~\cite{ref23} retained 23 of 443 metallic borides for further
evaluation. For $\mathrm{TaMo_{2}B_{2}}$, they obtained $\lambda_{\Gamma}=0.93$, a full-zone
$\lambda$ of 0.81 and a predicted $T_{\mathrm{c}}$ near 12~K. The same screen missed
$\mathrm{Mo_{2}IrB_{2}}$, a known superconductor with $T_{\mathrm{c}}=3.6$~K, because much of its
coupling occurs away from $\Gamma$~\cite{ref23}.

A complementary approach is to design the boron framework around a different structural motif.
Examples include boron clathrates in the Mg--La--B system~\cite{ref25} and borides derived from a
hydride prototype~\cite{ref26}. Deng et al.~\cite{ref26} used the $\mathrm{Mg_{2}IrH_{6}}$
structure as a template for constructing $\mathrm{M_{2}XB_{6}}$ borides. In
$\mathrm{Mg_{2}IrB_{6}}$, a three-dimensional B--B network reinforced by Ir--B hybridization
supports $\lambda=1.24$ and a predicted $T_{\mathrm{c}}$ of 32.1~K. The structure lies 36~meV per
atom above the convex hull and has no imaginary phonon branches in the reported calculations.

In the Li--B--C system at 100~GPa, $\mathrm{LiB_{3}C}$ stood out in a zone-center
screen~\cite{ref27}. The full calculation traced much of the coupling to B/C stretching branches
near $\Gamma$. The harmonic estimate gave $\lambda=1.40$ and $T_{\mathrm{c}}$ near 22~K for
$\mu^{*}=0.10$, although one of these branches was strongly anharmonic~\cite{ref27}. For
ambient-pressure searches, the question is whether the bond-stretching response can be retained in
a framework stabilized by chemical substitution.

\begin{figure*}[t]
  \centering
  \includegraphics{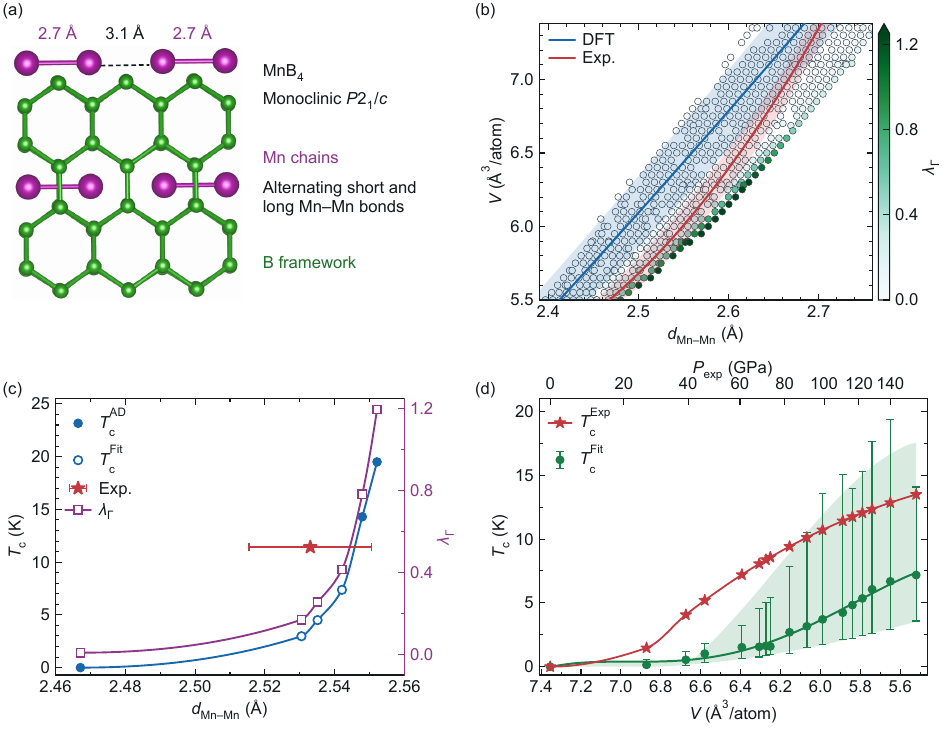}
  \caption{Structural sensitivity of superconductivity in $\mathrm{MnB_{4}}$~\cite{ref30,ref53}.
(a) Alternating Mn--Mn distances. (b) Colors indicate $\lambda_{\Gamma}$ for 558 of the 561
geometries sampled in Ref.~\cite{ref30}. The color scale saturates at $\lambda_{\Gamma}=1.25$. Blue
and red curves trace the DFT and experimental paths. The bands show the spread in dimer length due
to zero-point motion (blue) and the uncertainty in the diffraction refinement (red). (c) At
5.89~\AA$^3$ per atom, filled and open circles show Allen--Dynes and fitted $T_{\mathrm{c}}$
values. Squares give $\lambda_{\Gamma}$. The star and horizontal bar mark the measured
$T_{\mathrm{c}}$ and the uncertainty in distance. (d) Measured (red stars) and fitted (green
circles) $T_{\mathrm{c}}$ versus atomic volume. The top axis gives the experimental pressure. Green
bars and shading show the propagated range of $T_{\mathrm{c}}$ and its smoothed envelope.}
  \label{fig:mnb4}
\end{figure*}

In layered borocarbides, the B/C sheets can supply the $\sigma$ states and bond-stretching
vibrations, while a change in the intervening metal layers can modify softer lattice modes.
$\mathrm{LiB_{2}C_{2}}$ illustrates the incentive for separating these functions. Its calculated
$\lambda$ of 1.07 and $T_{\mathrm{c}}$ of 42.2~K are attractive, but its energy lies 232~meV per
atom above the Li--B--C convex hull~\cite{ref52}. The design problem is to stabilize the layered
structure while retaining holes in the B/C $\sigma$ bands.

In the ordered cell shown in Fig.~\ref{fig:borocarbides}(a), one of three Li sites is occupied by
K. Generalizing this arrangement to $\mathrm{XM_{2}B_{6}C_{6}}$ gives 594 choices of the two metal
species, including the single-metal limits~\cite{ref52}. Replacing Li with K or Rb changes the
interlayer forces while preserving the nominal valence. Among the 366 quaternary compositions with
$\Gamma$-point results, 213 passed the phonon screen~\cite{ref52}. Figure~\ref{fig:borocarbides}(b)
shows the 202 structures in this subset with $0<\lambda_{\Gamma}<4$.

A negative reaction energy $E_{\mathrm{f}}$ in Fig.~\ref{fig:borocarbides}(b) places
$\mathrm{XM_{2}B_{6}C_{6}}$ below $2\,\mathrm{MB_{2}C_{2}}+\mathrm{XB_{2}C_{2}}$ in
energy~\cite{ref52}. Other decomposition products could be more favorable.
$\mathrm{KLi_{2}B_{6}C_{6}}$ and $\mathrm{RbLi_{2}B_{6}C_{6}}$ gain about 63 and 90~meV per atom
relative to these references, whereas $\mathrm{AgNa_{2}B_{6}C_{6}}$ lies about 12~meV per atom
above them~\cite{ref52}. Despite this variation in reaction energy, all three compounds have
similar $\lambda_{\Gamma}$ values ($\sim\!1.52$).

The Li and Na hosts respond to substitution in opposite ways. K and Rb increase the lattice
parameter $c$ of $\mathrm{LiB_{2}C_{2}}$ from 7.29~\AA{} to 8.99 and 9.30~\AA{}, respectively, and
weaken direct bonding between the inserted metal and the sheets. Both compounds exhibit harder
low-frequency branches. Ag contracts the Na host and strengthens metal--layer bonding, removing the
imaginary modes of $\mathrm{NaB_{2}C_{2}}$. In both cases the in-plane B--C bonds remain
strong~\cite{ref52}.

The frequency dependence of the coupling clarifies what survives this rearrangement
(Fig.~\ref{fig:borocarbides}(c)). $\mathrm{KLi_{2}B_{6}C_{6}}$ retains a sharp feature near 24~THz,
while $\mathrm{AgNa_{2}B_{6}C_{6}}$ gains substantial spectral weight near 20~THz. Integrating the
spectra above 10~THz gives contributions to $\lambda$ of about 0.56 in $\mathrm{LiB_{2}C_{2}}$,
0.55 in $\mathrm{KLi_{2}B_{6}C_{6}}$ and 0.66 in $\mathrm{AgNa_{2}B_{6}C_{6}}$. Most of the
reduction in $\lambda$ upon replacing Li with K occurs below 10~THz. This frequency partition
illustrates the redistribution of coupling, although assigning a vibration to a particular atom
also requires the mode eigenvectors~\cite{ref52}.

The K- and Rb-substituted compounds have the same reported coupling, $\lambda=0.88$, with predicted
$T_{\mathrm{c}}$ values of 37.0~K for $\mathrm{KLi_{2}B_{6}C_{6}}$ and 35.7~K for
$\mathrm{RbLi_{2}B_{6}C_{6}}$. For $\mathrm{AgNa_{2}B_{6}C_{6}}$, the published calculation gives
$\lambda=1.16$ and $T_{\mathrm{c}}=41.5$~K~\cite{ref52}.

In contrast, $\mathrm{TcCa_{2}B_{6}C_{6}}$ accumulates about 81\% of its coupling below 10~THz,
compared with 37\% for $\mathrm{KLi_{2}B_{6}C_{6}}$. Technetium d states near the Fermi level
couple strongly to low-frequency metal vibrations, giving $\lambda=2.14$ in the nonmagnetic
calculation. A lower-energy magnetic solution develops imaginary phonons~\cite{ref52}. This example
shows why the magnetic state used to compute the spectrum must also be tested for stability.

\subsection{Structural sensitivity of superconductivity in \texorpdfstring{$\mathrm{MnB_{4}}$}{MnB4} under pressure}
\label{sec:mnb4-epc}

Pressure experiments on $\mathrm{MnB_{4}}$ revealed superconductivity above approximately 30~GPa
and an onset $T_{\mathrm{c}}$ reaching 14.2~K near 150~GPa~\cite{ref53}. The monoclinic symmetry
persists under compression. Within that symmetry, however, Mn atoms form chains with alternating
short and long separations (Fig.~\ref{fig:mnb4}(a)). The shorter separation,
$d_{\mathrm{Mn}\text{--}\mathrm{Mn}}$, is the intradimer distance. Two structures with the same
atomic volume can therefore have different degrees of dimerization and markedly different
electronic spectra~\cite{ref30}.

Wang et al.~\cite{ref30} evaluated $\lambda_{\Gamma}$ for 561 geometries spanning both the atomic
volume and the intradimer distance. At fixed composition and symmetry, this scan addresses a
question that also arises in ambient-pressure searches. How precisely must the internal coordinates
be known to predict $T_{\mathrm{c}}$? Figure~\ref{fig:mnb4}(b) suggests that at fixed volume the
Mn--Mn dimer is longer in the diffraction refinement than in the structure relaxed using density
functional theory (DFT). The strongest coupling occurs along a narrow strip on the longer-distance
side of the map. Compression can shorten the average Mn--Mn separation while bringing the
experimental structure closer to this strip. A calculation that follows only the minimum-energy
distance at each volume can consequently miss the region of strong coupling.

Near 110~GPa, at a volume of 5.89~\AA$^3$ per atom, the calculated energy minimum occurs at a dimer
length of approximately 2.47~\AA{}, whereas the experimental structural estimate gives 2.533~\AA{}.
At the shorter distance $\lambda_{\Gamma}$ is only about 0.01. The experimental interval extends to
about 2.551~\AA{}, where the response is already steep. Evaluating EPC at just one relaxed
structure therefore samples a particularly weakly coupled geometry.

Both electronic and vibrational changes contribute to the steep response. In a scan near
5.90~\AA$^3$ per atom, increasing the dimer length from approximately 2.532 to 2.554~\AA{} raises
the calculated density of states at the Fermi level from 0.57 to 0.84 states per eV per Mn. Over
the same interval, the screened energy of a Mn vibration falls from 27.5 to 14.0~meV, whereas the
unscreened value falls only from 32.4 to 30.0~meV~\cite{ref30}. The growing difference between the
screened and unscreened energies indicates stronger electronic screening as the dimer lengthens.

This sensitivity carries over to the transition temperature (Fig.~\ref{fig:mnb4}(c)). At
5.89~\AA$^3$ per atom, an increase in $d_{\mathrm{Mn}\text{--}\mathrm{Mn}}$ from 2.548 to
2.552~\AA{} raises $\lambda_{\Gamma}$ from 0.78 to 1.20 and the Allen--Dynes estimate of
$T_{\mathrm{c}}$ from 14.3 to 19.5~K. The change in distance is smaller than the experimental
uncertainty of $\pm 0.018$~\AA{} near 110~GPa.

For selected geometries, the fit of the calculated $T_{\mathrm{c}}$ to $\lambda_{\Gamma}$ gave
$R^{2}=0.983$~\cite{ref30}. This calibration applies to the sampled structures of
$\mathrm{MnB_{4}}$. Following the experimental volume path gives an asymmetric range of
$T_{\mathrm{c}}$ values because the response to dimer length is nonlinear (Fig.~\ref{fig:mnb4}(d)).
Near 140~GPa the central estimate is 6.69~K, but the range extends from 2.89 to 19.37~K and
includes the measured 12.85~K. Within the experimental uncertainty in the Mn positions,
phonon-mediated pairing is thus consistent with the observed transition at this pressure.

Near 61~GPa, however, even the upper estimate of 3.2~K falls below the measured 7.2~K. Radevych et
al.~\cite{ref54} found that $\mathrm{MnB_{4}}$ is close to an altermagnetic instability and
proposed that the associated spin fluctuations could favor extended $s$-wave pairing. The
discrepancy in $T_{\mathrm{c}}$ alone cannot establish this mechanism. A discriminating test would
combine tighter constraints on the Mn positions with calculations of the phonon and magnetic
responses at the same geometries~\cite{ref30,ref54}. Section~\ref{sec:mnb4-sf} reports the magnetic
part of such a test.

The $\mathrm{MgNiB_{4}}$ and $\mathrm{MnB_{4}}$ examples suggest a practical extension of
high-throughput screening. Once a promising composition has been found, the same descriptor can be
followed along a soft-mode eigenvector or over the range of internal coordinates allowed by
diffraction. A sharp change in $\lambda_{\Gamma}$ then identifies the structural parameter that
most needs to be constrained before comparing theory with experiment.

\section{Beyond conventional EPC screening}
\label{sec:beyond-epc}

In $\mathrm{MnB_{4}}$, spin fluctuations have been proposed as a direct source of
pairing~\cite{ref54}. Magnetic correlations can also affect superconductivity indirectly by
changing the phonon spectrum, as the instability of magnetic $\mathrm{TcCa_{2}B_{6}C_{6}}$
illustrates~\cite{ref52}. These two effects call for different calculations. The first depends on
how spin fluctuations scatter electrons between states on the Fermi surface. The second depends on
how the magnetic state changes the restoring forces on the atoms. We examine the latter effect
first in $\mathrm{YBa_{2}Cu_{3}O_{6+\mathit{x}}}$ (YBCO).

\begin{figure*}[t]
  \centering
  \nocite{ref55,ref56}
  \includegraphics{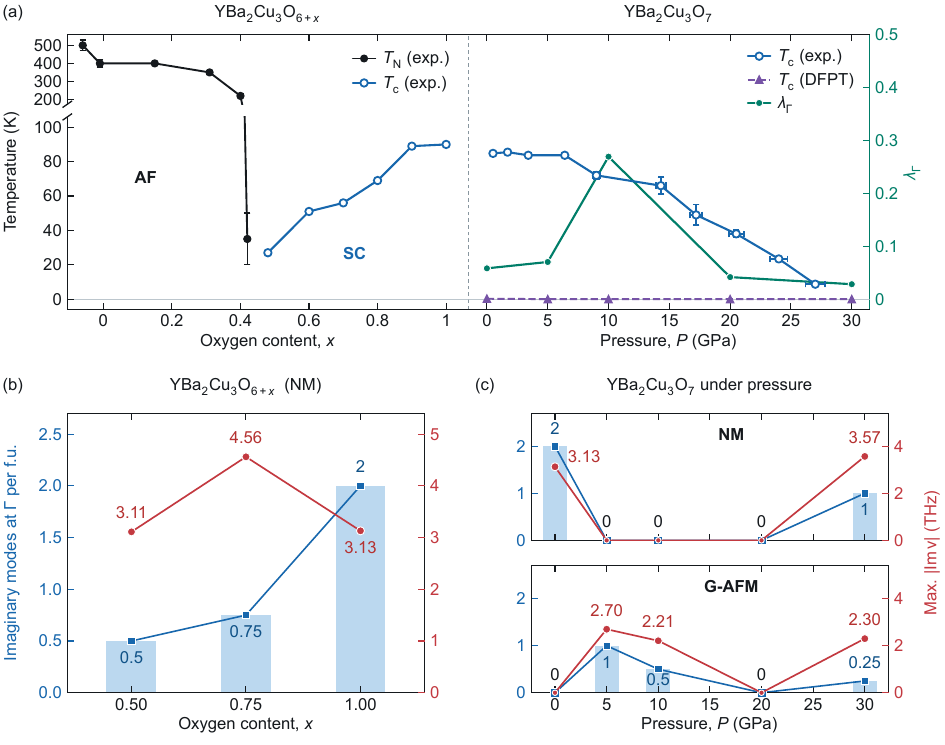}
  \caption{Superconductivity and lattice instabilities in $\mathrm{YBa_{2}Cu_{3}O_{6+\mathit{x}}}$.
(a) Left, experimental $T_{\mathrm{N}}$ and $T_{\mathrm{c}}$ versus oxygen content
$x$~\cite{ref57}. Right, measured $T_{\mathrm{c}}$ of polycrystalline
$\mathrm{YBa_{2}Cu_{3}O_{7}}$~\cite{ref58} and PBE-based DFPT estimates of $T_{\mathrm{c}}$ versus
pressure. The right axis shows $\lambda_{\Gamma}$ from r\textsuperscript{2}SCAN frozen-phonon
calculations. (b) Oxygen dependence of $\Gamma$-point instabilities in the NM state. (c) Pressure
dependence of $\Gamma$-point instabilities in NM and G-AFM $\mathrm{YBa_{2}Cu_{3}O_{7}}$. In (b)
and (c), all calculations use r\textsuperscript{2}SCAN. Blue bars and squares give the number of
imaginary modes per formula unit. Red circles give the maximum imaginary frequency magnitude. Zero
indicates no imaginary modes at $\Gamma$ of the simulation cell.}
  \label{fig:ybco}
\end{figure*}

\subsection{Magnetic order and lattice stability in \texorpdfstring{$\mathrm{YBa_{2}Cu_{3}O_{6+\mathit{x}}}$}{YBa2Cu3O6+x}}
\label{sec:ybco}

In $\mathrm{YBa_{2}Cu_{3}O_{6+\mathit{x}}}$, the distinction between long-range order and local
spin correlations is particularly important. In the insulating parent compound
$\mathrm{YBa_{2}Cu_{3}O_{6}}$, Ning et al.~\cite{ref55} found that antiferromagnetic (AFM) order
hardens several Cu--O stretching modes and brings their frequencies closer to experiment. In a
subsequent comparison of exchange--correlation functionals~\cite{ref56}, they found that
r\textsuperscript{2}SCAN stabilizes the G-type AFM ground state without a Hubbard $U$, whereas PBE
yields a nonmagnetic state and softer Cu--O breathing modes. How the lattice responds to local spin
correlations in the oxygenated metal is less clear.

Figure~\ref{fig:ybco}(a) shows how the N\'eel temperature $T_{\mathrm{N}}$ and the superconducting
transition temperature $T_{\mathrm{c}}$ vary with oxygen content $x$ in
$\mathrm{YBa_{2}Cu_{3}O_{6+\mathit{x}}}$~\cite{ref57}. As $x$ increases, long-range AFM order
disappears and superconductivity emerges. In fully oxygenated polycrystalline
$\mathrm{YBa_{2}Cu_{3}O_{7}}$, the measured $T_{\mathrm{c}}$ decreases substantially under
pressure~\cite{ref58}. Our PBE-based DFPT calculations yield $T_{\mathrm{c}}$ values close to zero
throughout the pressure range, consistent with earlier work indicating that conventional EPC alone
cannot account for the high $T_{\mathrm{c}}$ of $\mathrm{YBa_{2}Cu_{3}O_{7}}$~\cite{ref59}.

The improved description of phonons in the parent compound~\cite{ref55,ref56} prompted us to
examine EPC in $\mathrm{YBa_{2}Cu_{3}O_{7}}$ with r\textsuperscript{2}SCAN. Since the DFPT
implementation used here did not support r\textsuperscript{2}SCAN, we evaluated the zone-center
coupling $\lambda_{\Gamma}$ using the frozen-phonon method. The $\lambda_{\Gamma}$ values in
Fig.~\ref{fig:ybco}(a) peak at 10~GPa and do not follow the measured decrease in $T_{\mathrm{c}}$.
This comparison probes the pressure dependence of zone-center coupling only and provides no direct
estimate of $T_{\mathrm{c}}$ with r\textsuperscript{2}SCAN.

When a $\Gamma$-point mode is unstable, the interpretation of $\lambda_{\Gamma}$ depends on how
that mode is treated in Eq.~\eqref{eq:gamma}. In our nonmagnetic (NM) r\textsuperscript{2}SCAN
calculations, all three compositions exhibit unstable modes at $\Gamma$ of their respective
simulation cells (Fig.~\ref{fig:ybco}(b)). For $x=0.50$, 0.75, and 1.00, the numbers of unstable
modes per formula unit are 0.50, 0.75, and 2.00, respectively. The corresponding maximum imaginary
frequency magnitudes are 3.11, 4.56, and 3.13~THz. For $x=1.00$, the NM calculation with PBE yields
no imaginary $\Gamma$-point modes, showing that the predicted instability is sensitive to the
choice of functional.

Even in the absence of long-range AFM order, neutron scattering reveals spin fluctuations in
superconducting $\mathrm{YBa_{2}Cu_{3}O_{6.5}}$~\cite{ref60}. Local magnetic moments and
short-range spin correlations may therefore persist beyond the loss of long-range AFM order and
help stabilize the lattice. Neglecting these magnetic degrees of freedom may account for some of
the instabilities in the NM calculations. To examine how magnetic order affects lattice dynamics,
we compare the NM and G-type antiferromagnetic (G-AFM) calculations for
$\mathrm{YBa_{2}Cu_{3}O_{7}}$ under pressure using r\textsuperscript{2}SCAN
(Fig.~\ref{fig:ybco}(c)). The static G-AFM state serves as a reference for this comparison and does
not capture the fluctuating spins of superconducting YBCO.

At ambient pressure, the NM calculation yields two imaginary modes at $\Gamma$, whereas the G-AFM
calculation yields none. At 5 and 10~GPa, only the G-AFM calculations yield imaginary modes, with
maximum magnitudes of 2.70 and 2.21~THz, respectively. Neither configuration exhibits imaginary
$\Gamma$-point modes at 20~GPa. At 30~GPa, instabilities reappear in both configurations, with
maximum imaginary frequency magnitudes of 3.57~THz for NM and 2.30~THz for G-AFM. Brillouin-zone
folding in the larger G-AFM cell complicates a direct comparison of individual modes. Nevertheless,
these trends raise the possibility that magnetic correlations harden some phonon modes and soften
others, motivating an explicit treatment of the coupling between spin correlations and lattice
vibrations in YBCO.

These findings raise the question of how to treat unstable phonon modes in DFPT-based EPC
calculations. In practice, such modes are sometimes excluded when evaluating the Eliashberg
spectral function. This procedure leaves the underlying lattice instability
unresolved~\cite{ref17}. If magnetic correlations or coupled spin--lattice dynamics stabilize these
modes, the resulting low-energy excitations may contribute appreciably to EPC. Omitting them could
therefore introduce considerable uncertainty into the calculated coupling strength.

To test whether spin correlations can stabilize these modes in YBCO, we propose adapting the
Lagrangian formalism developed by Ren et al.~\cite{ref61} for magnetic insulators. We combine the
lattice and spin degrees of freedom in a generalized coordinate vector,
\begin{equation}
\label{eq:coordinates}
\mathbf{q}=\begin{pmatrix}\mathbf{u}\\\mathbf{s}\end{pmatrix},
\end{equation}
where $\mathbf{u}$ and $\mathbf{s}$ denote atomic displacements and spin fluctuations,
respectively. The effective Lagrangian takes the form
\begin{equation}
\label{eq:lagrangian}
\mathcal{L}=\frac{1}{2}\dot{\mathbf{q}}^{\mathrm{T}}M\dot{\mathbf{q}}
-E(\mathbf{q})+\hbar\mathbf{A}(\mathbf{q})\cdot\dot{\mathbf{q}},
\end{equation}
where $M$ is the generalized mass matrix, $E$ is the potential energy, and $\mathbf{A}$ is the
Berry connection in the space of generalized coordinates. In the harmonic approximation, small
deviations from a stationary configuration obey the coupled Euler--Lagrange equations
\begin{equation}
\label{eq:motion}
M\ddot{\mathbf{q}}=-K\mathbf{q}+G\dot{\mathbf{q}}.
\end{equation}

The generalized Hessian $K$ and the matrix $G$ ($\hbar$ times the Berry curvature) can be written
in block form as
\begin{equation}
\label{eq:blocks}
K=\begin{pmatrix} K_{pp} & K_{ps} \\ K_{sp} & K_{ss} \end{pmatrix},\qquad
G=\begin{pmatrix} G_{pp} & G_{ps} \\ G_{sp} & G_{ss} \end{pmatrix}.
\end{equation}

The subscripts $p$ and $s$ denote the phonon and spin sectors, respectively. The off-diagonal
blocks describe how lattice vibrations couple to spin excitations. This coupling can shift phonon
frequencies in either direction and, where symmetry permits, give rise to hybrid magnon--phonon
modes.

Applying this framework to metallic YBCO may require an explicit treatment of longitudinal spin
fluctuations and the frequency dependence of the magnetic response. Such an extension would allow
us to test whether spin correlations stabilize the modes that are unstable in the NM calculations
and to reassess their potential contributions to superconductivity.

\subsection{Screening for spin-fluctuation pairing}
\label{sec:spin-fluctuations}

Spin fluctuations (SF) can enhance the quasiparticle mass even when their net contribution to
pairing is small. For singlet pairing, magnetic scattering between regions of opposite gap sign
favors pairing, whereas scattering between regions of equal sign opposes it~\cite{ref62}. In
cuprates, Heier and Savrasov~\cite{ref63} found that mass renormalization partly offsets the
increased pairing strength near a magnetic instability.

Consider an even-parity singlet gap of equal magnitude and opposite sign on two Fermi surface
sheets. Let $f$ be the fraction of the static SF scattering weight connecting the two sheets. For
isotropic spin response and a scalar exchange vertex, the mass enhancement parameter $\lambda_{Z}$,
pairing strength $\lambda_{\Delta}$ and effective coupling $g$ in this model are related by
\begin{equation}
\label{eq:spin-pairing}
\lambda_{\Delta}=(2f-1)\lambda_{Z},\qquad
g=\frac{\lambda_{\Delta}}{1+\lambda_{Z}}.
\end{equation}

At $f=1/2$, intersheet and intrasheet contributions to pairing cancel for any $\lambda_{Z}$. The
uniform susceptibility alone cannot distinguish these processes. A magnetic screen must retain the
wave vectors that connect different regions of the Fermi surface. When the gap symmetry is unknown,
we propose projecting the scattering interaction onto several trial gap functions allowed by the
crystal symmetry. For each trial gap of constant magnitude, $f$ in Eq.~\eqref{eq:spin-pairing} is
the fraction of the total static scattering weight that connects regions of opposite gap sign.

We propose two routes to the scattering weights. The first adapts the Hopfield approach in
Eq.~\eqref{eq:hopfield} to constrained magnetic calculations~\cite{ref64,ref65}. The electronic
factor is $\eta_{\mathrm{mag}}=N_{\mathrm{F}}I_{\mathrm{ex}}^2/4$, where $N_{\mathrm{F}}$ is the
density of states per spin per cell and $I_{\mathrm{ex}}$ is the induced exchange splitting per
unit moment after subtracting the constraining field. The energy curvature for a small spin
modulation at wave vector $q$ gives the magnetic stiffness $K(q)$. For one isotropic magnetic
moment per cell, the susceptibility summed over three spin components is $\chi(q,0)=3/K(q)$. The
product $\eta_{\mathrm{mag}}\chi(q,0)$ then weights scattering between Fermi surface states
separated by $q$.

The second route calculates $\chi(q,i\nu)$ directly from the electronic bands and applies the same
Fermi surface weights at each imaginary frequency. The frequency dependence matters when competing
fluctuations occur on different energy scales~\cite{ref66}. A repulsive contribution that dominates
at zero frequency may decay faster than an attractive contribution as $\nu$ increases. Rejecting a
material on the basis of the static projection alone could then miss a pairing instability. As a
first test, we propose evaluating the susceptibility at zero and three logarithmically spaced
nonzero imaginary frequencies. Additional frequencies would be needed to check convergence when the
two contributions nearly cancel.

Both routes assume a stable, centrosymmetric paramagnetic metal with weak spin--orbit coupling. A
negative $K(q)$ calls for a calculation allowing magnetic order. The imaginary phonons in
Fig.~\ref{fig:ybco} measure a different curvature, with respect to atomic displacements. Applying
this model to YBCO would require separate tests of magnetic stability and of the scalar exchange
approximation.

\subsection{Spin-fluctuation pairing in compressed \texorpdfstring{$\mathrm{MnB_{4}}$}{MnB4}}
\label{sec:mnb4-sf}

In a recent study~\cite{ref67} of $\mathrm{MnB_{4}}$, we tested the proposal of Ref.~\cite{ref54}
using the JAMES code~\cite{ref68}. Following the second route in
Section~\ref{sec:spin-fluctuations}, we calculated the spin susceptibility $\chi(q,i\nu)$ of the
four Mn sites from the nonmagnetic PBE bands using the random phase approximation with a local
interaction $I$. We obtained this interaction directly from the self-consistent PBE response to a
small field that polarizes the two Mn dimers in opposite directions, as in the altermagnetic
pattern of Ref.~\cite{ref54}. We then solved the linearized gap equation with mass renormalization
for the singlet and triplet representations. Its leading eigenvalue $\Lambda$ reaches unity at
$T_{\mathrm{c}}$. It is not a coupling constant and cannot be added to $\lambda$. We compared the
cell of Ref.~\cite{ref54} (5.495~\AA$^3$ per atom,
$d_{\mathrm{Mn}\text{--}\mathrm{Mn}}=2.401$~\AA{} after relaxation) with a cell matching the volume
and dimer length of the strongly coupled geometry in Fig.~\ref{fig:mnb4}(c) (5.89~\AA$^3$ per atom
and 2.548~\AA{}).

At the zone center, the bare static susceptibility is largest for the altermagnetic pattern. In the
relaxed structure, it exceeds the in-phase response by 36\%. Interband transitions above 1~eV
supply 85\% of the staggered response, whereas the Fermi-surface term contributes only 2\%. A Bloch
state with equal Mn weight on the two dimers has no diagonal matrix element of the staggered field.
The low-energy fluctuations at small $q$ are predominantly in phase. The largest static response
lies at a finite wave vector. For the two structures, $I$ is 0.56 and 0.79 times the value
$I_{\mathrm{c}}$ at which the first magnetic instability appears on the $12^3$ momentum mesh.

The leading solution is an $A_{\mathrm{g}}$ singlet whose gap changes sign between bands 54 and 55.
In the relaxed structure, the singlet and triplet eigenvalues are too close for a reliable symmetry
assignment. At 14~K, $\Lambda$ is 0.02 for the relaxed structure and 0.12 for the longer dimer
(0.10--0.15 for the momentum meshes tested). Cooling to 1~K raises these values only to 0.03 and
0.19. For the longer dimer at 14~K, scattering between the two bands contributes $+0.61$ to
$\Lambda$ and scattering within bands contributes $-0.49$. This near cancellation is consistent
with Eq.~\eqref{eq:spin-pairing} for $f$ close to $1/2$. For momentum transfers with $\lvert
q_{\alpha}\rvert\leq 1/6$ in each reciprocal lattice coordinate, the staggered fluctuations favor
this gap ($+0.04$), but the in-phase fluctuations oppose it more than twice as strongly ($-0.09$).
The net pairing comes from interband scattering at larger $q$. Retaining only the staggered
fluctuations near the zone center gives $\Lambda=0.02$ and 0.07, with symmetry-independent upper
bounds of 0.04 and 0.13. The mass renormalization is also modest. The factor $Z$ averages 1.03 and
1.18 over the Fermi surface at the lowest Matsubara frequency.

Lengthening the dimer at fixed volume increases both $\Lambda$ and $\lambda_{\Gamma}$, but the
eigenvalue remains well below unity. In the relaxed structure $\Lambda$ reaches unity at 14~K only
if $I$ is raised to $0.99I_{\mathrm{c}}$. For the longer dimer, even $0.995I_{\mathrm{c}}$ gives
$\Lambda=0.71$. The local, static $I$ is the principal approximation of this calculation. The
influence of SF on a phonon-induced gap depends on the relative signs of the gap on the states they
connect. We did not calculate this effect or examine the larger volumes near 61~GPa. Within these
limits, SF alone cannot account for the observed transition. For the longer dimer, $\Lambda$ is
only 0.13 at the measured $T_{\mathrm{c}}$ of 11.4~K~\cite{ref67}, whereas EPC at the same volume
and dimer length gives an Allen--Dynes $T_{\mathrm{c}}$ of 14.3~K~\cite{ref30}. This comparison
supports phonon-mediated pairing in $\mathrm{MnB_{4}}$.

\section{Conclusions and outlook}
\label{sec:conclusions}

We have compared fast methods for evaluating EPC in high-throughput searches for ambient-pressure
superconductors. Hopfield-based methods combine estimates of electronic scattering with approximate
phonon moments or local force constants. Frozen-phonon methods probe band shifts or changes in
metallic screening for selected displacements. Wannier interpolation, improved integration schemes
and low-rank compression accelerate Brillouin-zone calculations based on microscopic matrix
elements. Machine learning can predict atomic Hopfield parameters or the Eliashberg spectral
function.

Of the 44 perovskite-derived hydrides, six meet our screening criteria in at least one calculation.
All six contain isolated $\mathrm{MH_{6}}$ octahedra. In these $\mathrm{X_{2}MH_{6}}$ compounds,
cation substitution tunes the hydrogen character of the states at the Fermi level. A key
experimental challenge is to retain full hydrogen occupancy. Hydrogenation of
$\mathrm{Mg_{2}IrH_{5}}$ bypassed $\mathrm{Mg_{2}IrH_{6}}$, while the superconducting phase
assigned to $\mathrm{Mg_{2}RhH_{6}}$ lost hydrogen on decompression to form insulating cubic
$\mathrm{Mg_{2}RhH_{5}}$~\cite{ref42,ref43,ref44}.

Among $\mathrm{MgB_{2}}$-related diborides, compounds with larger $\lambda_{\Gamma}$ tend to lie
farther above the convex hull~\cite{ref16,ref24}. In $\mathrm{MgNiB_{4}}$, a distortion that lowers
the energy by only 3~meV per atom reduces $\lambda_{\Gamma}$ by a factor of about
seven~\cite{ref16}. In $\mathrm{Mg_{2}IrB_{6}}$, a three-dimensional boron network supports strong
coupling ($\lambda=1.24$) without imaginary phonon modes~\cite{ref26}. In layered borocarbides,
isovalent substitution in the metal layers can stiffen soft modes while preserving strong coupling
to in-plane B--C stretching vibrations. Replacing one third of the Li atoms in
$\mathrm{LiB_{2}C_{2}}$ with K hardens the low-frequency branches, yet the contribution to
$\lambda$ above 10~THz changes only from 0.56 to 0.55~\cite{ref52}.

For systems with several coupled structural degrees of freedom, we propose constructing a complete
map of $\lambda_{\Gamma}$ over the experimentally accessible range of structural parameters. In
$\mathrm{MnB_{4}}$ under pressure, varying both the atomic volume and the Mn--Mn intradimer
distance reveals a narrow region of strong coupling that the relaxed DFT path can miss
(Fig.~\ref{fig:mnb4})~\cite{ref30}. Such maps identify which coordinates require more precise
diffraction measurements and which structures warrant full EPC calculations. At two geometries of
$\mathrm{MnB_{4}}$, a full calculation of spin-fluctuation pairing gives gap-equation eigenvalues
no larger than 0.2 down to 1~K~\cite{ref67}, which supports phonon-mediated pairing in this
compound (Section~\ref{sec:mnb4-sf}).

Foundation models could make it practical to explore competing distortions for each composition in
a large-scale search. MatterGen~\cite{ref69} can propose crystal structures, and interatomic
potentials such as MACE~\cite{ref70} and MatterSim~\cite{ref71} can help relax them and locate
nearby energy minima. First-principles calculations can then resolve small energy differences and
provide the forces at fixed and relaxed electronic occupations needed to evaluate
$\lambda_{\Gamma}$. Comparing the resulting rankings with those from predicted Eliashberg
spectra~\cite{ref20} could help select candidates for full EPC calculations. Testing a sample below
the $\lambda_{\Gamma}$ threshold would also help identify compounds such as
$\mathrm{Mo_{2}IrB_{2}}$~\cite{ref23}, where much of the coupling occurs away from $\Gamma$.

Spin fluctuations can affect superconductivity through lattice dynamics and through the pairing
interaction itself. In YBCO, calculations of coupled spin and lattice dynamics could test whether
magnetic correlations stabilize the phonon modes that are unstable in the nonmagnetic calculation.
For SF-mediated singlet pairing, a screening method must weigh scattering between regions of
opposite gap sign against scattering between regions of the same sign. Constrained magnetic
calculations could provide a first estimate of these weights. When the two contributions compete,
sampling the susceptibility at a few imaginary frequencies could help resolve their different
energy scales. For both EPC and SF screening, a useful benchmark is the fraction of promising
candidates retained at a given computational cost, with full momentum- and frequency-dependent
calculations as the reference.

\begin{acknowledgments}
The work at Guangdong University of Technology was supported by the National Natural Science
Foundation of China (Grants No. 12504069 \& 12681260072). The work at Xiamen University was
supported by the National Natural Science Foundation of China (Grant No. T2422016). The work at
Jimei University was supported by the National Natural Science Foundation of China (Grant No.
12404077), the Natural Science Foundation of Fujian province (Grant No. 2024J01726), the Natural
Science Foundation of Xiamen (Grant No. 3502Z202372015), and the Research Foundation of Jimei
University (Grant No. ZQ2023013). V.A. was supported by the U.S. Department of Energy, Office of
Basic Energy Sciences, Division of Materials Science and Engineering. Ames National Laboratory is
operated for the U.S. Department of Energy by Iowa State University under Contract No.
DE-C02-07CH11358.
\end{acknowledgments}

\bibliography{references}

\end{document}